# Flexible Temporal Settings for Single-shot Terahertz Detection using Higher-order Diffractions of a Grating

**ZHILI ZHANG (张至立)[†], HAOTIAN ZHANG (张昊天)[†], HAO CHU (储灏)[*]**

*School of Physics and Astronomy, Shanghai Jiao Tong University, Shanghai 200240, China*
*[†]These authors contributed equally to this work.*
**haochusjtu@sjtu.edu.cn*

**Single-shot detection of terahertz waveforms requires spatial broadening and encoding of the temporal profile of a femtosecond electro-optic sampling (EOS) pulse, so that different temporal delays are mapped to spatially separated parts of the EOS pulse for imaging and reconstruction of the terahertz electric field profile. This is typically realized with the help of a custom-made echelon mirror. In the past, the $1^{st}$ order diffraction of a grating has also been employed for spatially encoding the EOS pulse. In this work, we investigate the use of higher-order diffractions of a grating for single-shot and single-pulse terahertz detection, demonstrating the flexible single-shot time window, excellent signal-to-noise ratio, and comparable detection bandwidth that may be realized for terahertz EOS. In addition, we demonstrate that a variety of commercially available reflection gratings with different specifications achieve comparable results. Finally, we illustrate our technique in the measurement of α-lactose monohydrate’s transmission spectrum. Our study demonstrates that the higher-order diffractions of a grating provide a convenient, flexible and cost-effective way for realizing single-shot terahertz EOS.**

Since its naissance in the late 1980s, time-domain terahertz spectroscopy has steadfastly integrated into physics, chemistry and biology research, providing important insights into a system’s electronic/structural dynamics as well as equilibrium electro-optical properties [1–9]. The temporal profile of a terahertz pulse encodes rich information including not only a finite amplitude spectrum but also the carrier phases of individual frequency components, which are particularly relevant, for example, for understanding the superconducting phase transition. Therefore, experimentally assessing the complete terahertz waveform with both accuracy and efficiency is fundamental to time-domain terahertz spectroscopy. This is typically achieved through electro-optic sampling (EOS) of the terahertz waveform inside a nonlinear optical crystal, where the terahertz field induces an ellipticity to the EOS pulse proportional to the terahertz electric field amplitude. The latter can be projected as a polarization rotation of EOS pulse, resolvable from its two orthogonal linear components. By scanning the delay between the EOS pulse and the terahertz field, the time-domain electric field profile of the latter is resolved. By leveraging frequency modulation and demodulation based on a high repetition rate laser source and a lock-in amplifier, this method generally achieves a good signal-to-noise ratio at the expense of significant feedback latency and substantial wasted terahertz waveform information due to the step-by-step nature of data acquisition. For example, resolving a 10 ps-long terahertz waveform from a 1 kHz repetition source with 100 fs temporal resolution often takes $\gg$ 1 minute to complete. For low repetition sources or terahertz sources manifesting significant shot-to-shot fluctuations [10–12], and for applications requiring fast waveform visualization or the resolution of individual terahertz pulses (e.g. for studying irreversible or non-repeatable processes), single-shot detection of terahertz waveforms, which does not waste any waveform information, is much desired. This can be achieved by encoding temporal delays of the EOS pulse (i.e. after broadening it to appropriate pulse duration to match the terahertz pulse duration) into spatial (or spectral) dimensions and imaging the spatial modulation of the EOS pulse induced by the terahertz field (Fig. 1) [13–20]. The broadening and the temporal-to-spatial encoding of the EOS pulse is typically realized with the help of a custom-made echelon mirror [14,15,17,18], consisting of micrometer-sized steps in a lateral direction which introduce discrete steps of linearly-increasing delays inside the reflected EOS pulse. The custom-made echelon mirror, however, entails significant cost and limited selection options which constrain its wide applications in single-shot EOS implementation.

In addition to echelon mirrors, it has been shown that a transmission or reflection diffraction grating (or a pair of them) may also be used for broadening and temporal-to-spatial encoding of the EOS pulse [11,12,16,20,21]. For a reflection grating, the diffraction condition is:

$$m\lambda = d(\sin\alpha + \sin\beta),$$

where $m$ is the diffraction order, $d$ is the grating period, $\alpha$ and $\beta$ are the incident and diffraction angles. Differentiating on both sides gives the angular dispersion of the diffracted beam:

$$\frac{\mathrm{d}\beta}{\mathrm{d}\lambda} = \frac{m}{d\cos\beta}.$$

The angular dispersion introduces a pulse-front tilt $\gamma$ [22,23]:

$$\tan\gamma = \omega_0 \frac{\mathrm{d}\beta}{\mathrm{d}\omega} = -\frac{m\lambda_0}{d\cos\beta},$$

where $\omega_0$ and $\lambda_0$ are the central angular frequency and wavelength of the pulse. The pulse-front tilt establishes a space-to-time mapping [24]:

$$\frac{\mathrm{d}t}{\mathrm{d}x} = \frac{\tan\gamma}{c} \qquad \text{Eqn. (1).}$$

If $D_{\text{in}}$ is the diameter of the incident beam perpendicular to the propagation direction, the width of the diffracted beam perpendicular to its propagation direction is:

$$D_{\text{out}} = \frac{D_{\text{in}} * \cos\beta}{\cos\alpha} \qquad \text{Eqn. (2).}$$

Eqn. (1) and (2) lead to a temporal width of

$$\Delta T = \frac{D_{\text{out}}|\tan\gamma|}{c} = \frac{D_{\text{in}}|m|\lambda_0}{cd\cos\alpha} \qquad \text{Eqn. (3)}$$

for the diffracted pulse. In particular, Eqn. (3) suggests that the pulse width can be increased by increasing the incident beam size, the groove density, or the diffraction order. Since the incident beam size is practically constrained by the mirror and aperture size in the beam path, increasing the groove density or the diffraction order provides a more convenient way to extend the temporal window. In addition, Eqn. (3) also suggests that increasing the groove density ($\propto 1/d$) is equivalent to increasing the diffraction order $m$. Spiro and Lowe indeed proposed increasing grating groove density to extend the temporal width of the diffracted pulse [21]. Danailov *et al.* proposed using higher-order diffractions for bigger time windows, but stated that it requires optimized grating [25]. We note that reflection gratings typically manifest one strong diffraction order (either the $1^{\text{st}}$ order or the blaze angle diffraction), which was employed for single-shot terahertz EOS in the past. However, the intensity of the diffraction order, especially when used with low repetition laser sources, usually does not pose a limit for terahertz EOS. Therefore, in this study we demonstrate single-shot terahertz EOS using higher-order diffractions of a grating and show that they provide a convenient and cost-effective way to extend the EOS time window, bypassing the trouble associated with increasing the EOS beam size or swapping between gratings with different groove densities. We further compare single-shot EOS using higher-order diffractions of a grating with the effect of using a higher groove density, and show that the two approaches yield very similar results.

Figure 1 shows a schematic of our experimental setup. The monocycle terahertz field is produced by a spintronic emitter (TeraSpinTec T-Spin2) irradiated by 50 fs 800 nm pulses at 1 kHz repetition rate (Coherent Astrella), producing an estimated peak electric field of ~ 0.5 kV/cm at the focus in the EOS crystal (see Supplemental Document for details of the estimation). The EOS pulse is split from the same 800 nm pulse and sent towards a reflection grating realizing either 90° diffraction from incidence (for any diffraction orders) or Littrow-angle incidence. By adjusting the tilt of the grating, we can select a particular diffraction order to reflect and focus onto the EOS crystal. Upon diffraction, the 50 fs EOS pulse is stretched to picosecond timescale, which partially or fully overlaps with the terahertz pulse in time. The latter induces a spatially-varying ellipticity on the EOS pulse along its angularly dispersed direction in the EOS crystal, encoding the temporal profile of the terahertz electric field. The ellipticity profile is projected as intensity profiles $\{I_{\text{H}}, I_{\text{V}}\}$ by the Wollaston prism and imaged by a camera, from which we obtain the normalized signal $(I_{\text{H}} - I_{\text{V}})/(I_{\text{H}} + I_{\text{V}})$. We also record the terahertz field-off EOS beam intensity profiles $\{I_{\text{H}}^{\text{bg}}, I_{\text{V}}^{\text{bg}}\}$ whose normalized difference gives the EOS image background. After subtracting the normalized background off the normalized signal, we reconstruct the terahertz waveforms from the residual (see Supplemental Document for details of the reconstruction procedure). Visualization 1 and 2 demonstrate real-time visualizations of the terahertz field temporally scanning across the EOS beam, allowing for instantaneous feedback of a system's terahertz response.

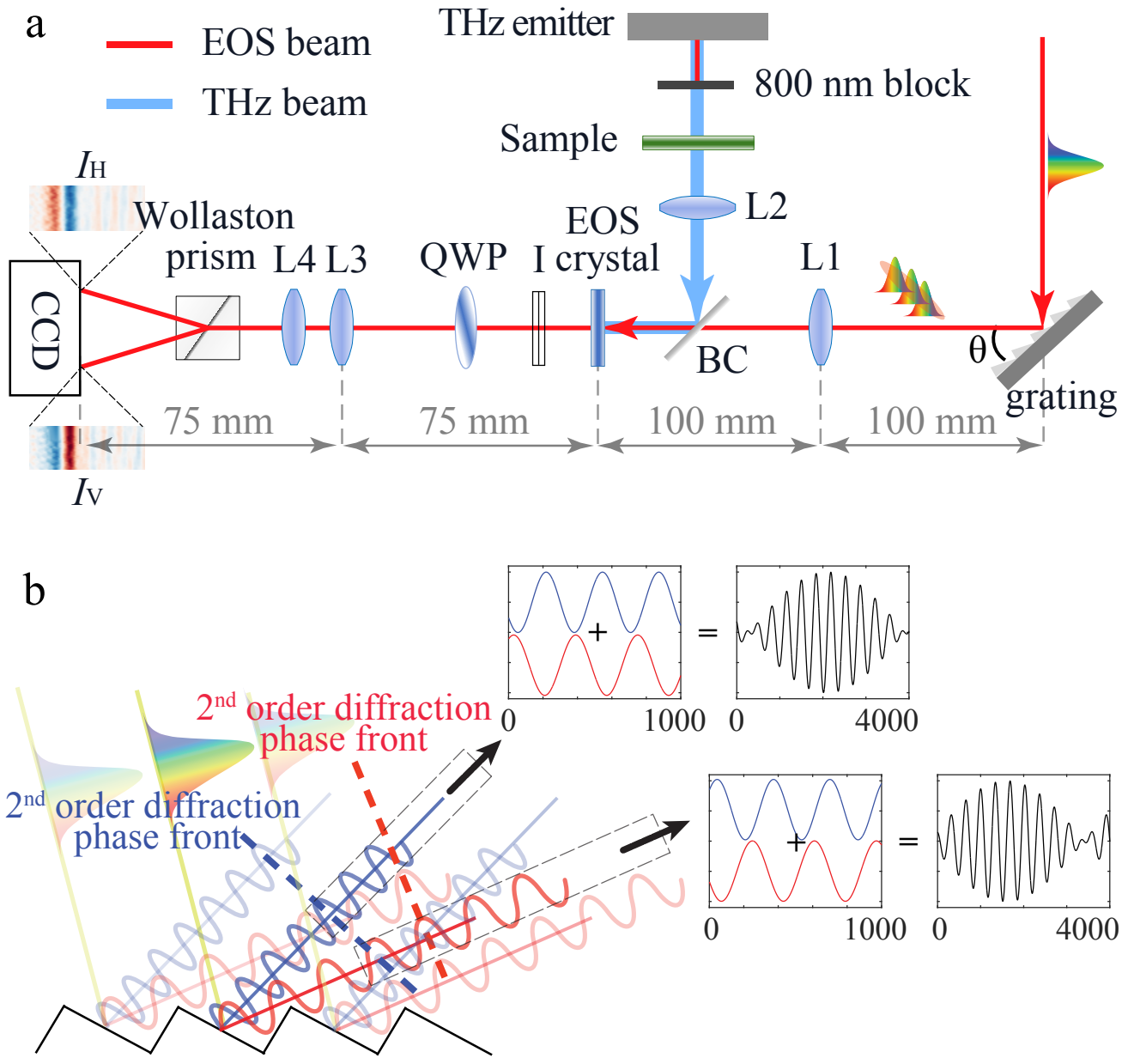

**Fig. 1** Grating-based single-shot terahertz detection setup. (a) Schematic of our optical set-up. BC: beam combiner; M: mirror; L: lens; QWP: quarter waveplate; I: iris (for blocking neighboring diffractions); EOS crystal: 1 mm-thick ZnTe. L4 is a cylindrical lens ($f$ = 50 mm) for shrinking the EOS beam profile perpendicular to the beam's temporal dispersion direction. The EOS pulse on the grating surface is imaged onto the camera (QHY-533c), with the EOS crystal falling on the focal point of L1 and L3 (and L2). The grating broadens a femtosecond EOS pulse to a spatially-encoded picosecond pulse. Also shown are images of the polarization-projected EOS pulse after interacting with the terahertz pulse inside the EOS crystal. Note that the rainbow coloring of the EOS pulse denotes its spectral components instead of a spatial or temporal chirp of the pulse. (b) Principles of spatial broadening and encoding of the femtosecond EOS pulse by a grating. The spectral components of the EOS pulse are diffracted into adjacent directions, resulting in a finite angle between their phase fronts (illustrated for the $2^{\text{nd}}$ order diffractions). The linearly-varying phase delay between the different spectral components of the diffracted beam leads to a spatially dependent intensity front (i.e. temporal carrier envelope), which is illustrated for the beating pattern resulting from two frequency components.

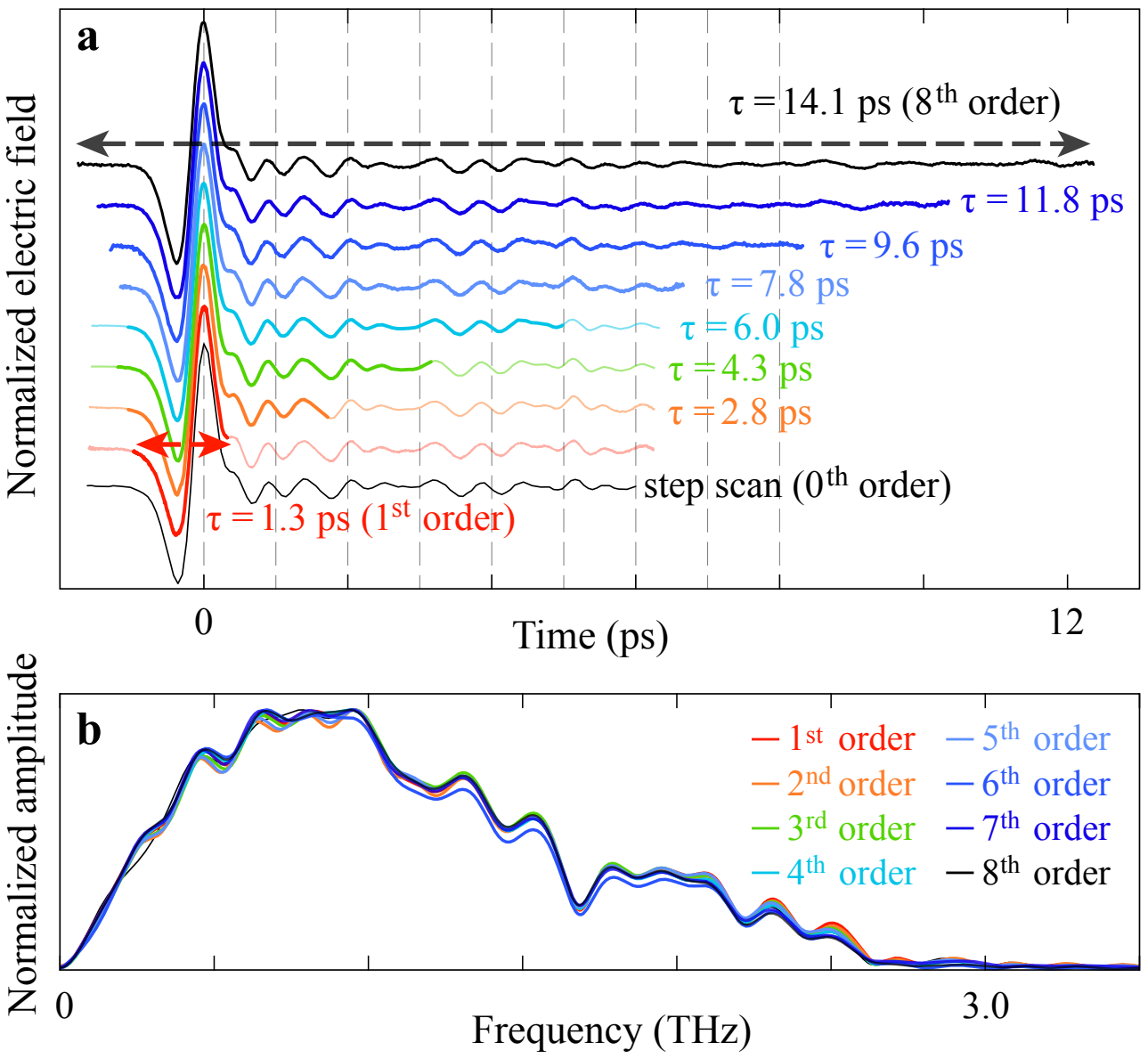

**Fig. 2** Single-shot terahertz detection using higher-order diffractions of a 50 lines/mm grating. The incident EOS pulse is 7 mm in FWHM. A 90° diffraction geometry is adopted. The intensity of each diffraction order is made approximately equal by employing ND filters in the beam path. Each frame of the EOS beam profile on the camera is accumulated for 90 ms. For reconstructing a single-time-window terahertz waveform, 20 image frames are averaged. (a) Time-domain terahertz waveforms (normalized by the maximum at $t = 0$ ps) measured with the $1^{st}$ to $8^{th}$ order diffractions, compared with conventional step-by-step EOS scan using the $0^{th}$ order beam (average of three 12-minute scans with 300 steps at ~ 25 fs resolution). For lower diffraction orders, up to 21 consecutive time windows (333 fs apart from each other) are stitched together to produce the long waveforms. For each diffraction order, the intrinsic single-shot time window is indicated by the thick solid line, with its width ($\tau$) indicated by the colored numbers. (b) Fourier amplitude spectrum of the results in (a). See Supplemental Document for the $10^{th}$ order diffraction EOS result.

In Fig. 2, we demonstrate single-shot terahertz EOS using the higher-order diffractions of a 50 lines/mm reflection grating. With up to the $8^{th}$ order diffraction (corresponding to a single-shot time window of 14.1 ps), our measurements yield comparable results to conventional step-by-step EOS scan using a non-chirped $0^{th}$ order beam detected with two balanced photodiodes and a lock-in amplifier (Sine Scientific Instruments SSI OE2012). The spatial-to-temporal mapping based on the pixel position is remarkably linear across a big part of the EOS beam width even for high-order diffractions, as attested by the comparison with the step scan result in Fig. 2(a) and the nearly identical spectra between the different diffraction orders in Fig. 2(b), suggesting that the pulse front tilt by our 4f imaging system is insignificant [20]. Based on the interspacing between the receptive (red) pixels and the effective EOS beam image width, we estimate the time interval per pixel to be $\lesssim n \times 1.75$ fs for the $n$th order diffraction of this grating. Therefore, the pixel size becomes a limiting factor for time resolution and hence frequency bandwidth (i.e. for our 50 fs pulses *falling on each pixel*) only for diffraction orders $n > 30$. In practice, due to the varying diffraction limits of the different wavelength components of the terahertz field at the focal point on EOS crystal, a more tightly-focused and overlapping EOS pulse accesses more of the higher-frequency/shorter-wavelength components in the center of the terahertz focus, as discussed in ref [20]. Therefore, the size of the EOS beam focus on the EOS crystal, in addition to the choice of the EOS crystal itself (i.e. a 1 mm ZnTe allows detection up to ~ 3 THz), limit the terahertz detection bandwidth. With our focusing geometry, no degradation of the terahertz detection bandwidth is seen up to the $8^{th}$ order diffraction, consistent with our focal spot size estimation (see Supplemental Document). It is worth mentioning that using the $8^{th}$ order diffraction, single-time-window ($\tau = 14.1$ ps) data acquisition (i.e. 20 frames of 90 ms-integrated images) takes less than 7 seconds to complete. In comparison, the conventional step scan using the $0^{th}$ order beam spanning a time window of 7.5 ps as demonstrated in Fig. 2(a) takes ~ 36 minutes (i.e. averaging three 12-minute scans) to achieve good statistics on our sub-kV/cm terahertz field. It is clear that higher-order diffraction-based single-shot EOS scheme offers a significant advantage in data acquisition efficiency over conventional step scan method.

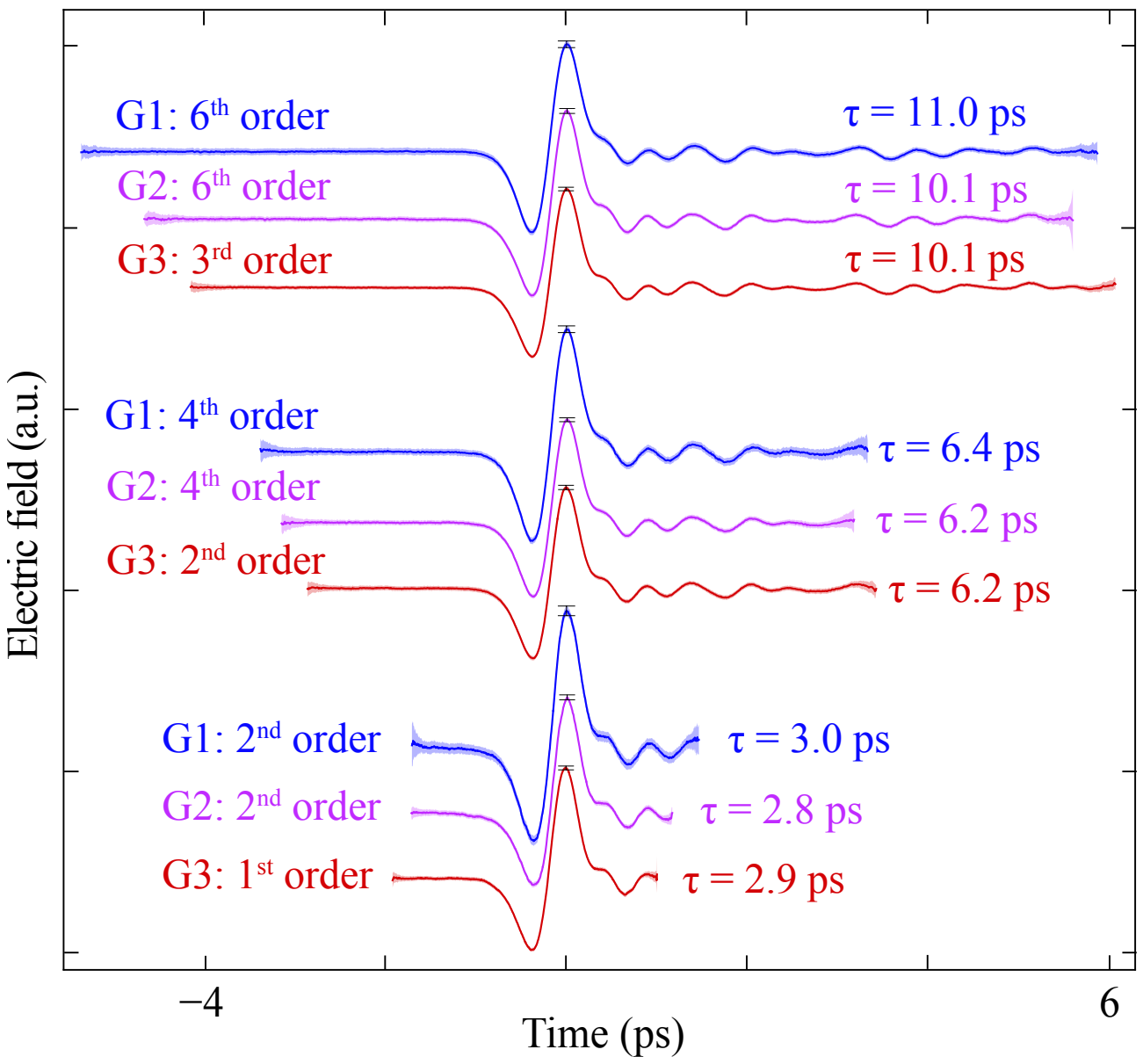

**Fig. 3** Comparison of different gratings for single-shot EOS. Single-pulse EOS images are acquired with 0.5 ms integration time on an Andor Luca EMCCD (temperature = -10 °C, no EM gain applied) synchronized with the laser source. For each grating setting, 200 image frames are acquired for statistical analysis. The solid lines represent the unnormalized statistical average of 200 single-pulse-reconstructed terahertz waveforms. The error bars at $t = 0$ ps indicate the standard deviation of the peak electric field. The colored shades on the terahertz waveforms indicate the standard deviation of the terahertz waveforms at other $t$. The grating specifications are, **G1**: 50 lines/mm, blaze wavelength = 1.2 μm, blaze angle = 1.72°; **G2**: 50 lines/mm, blaze wavelength = 5.0 μm, blaze angle = 7.18°; **G3**: 100 lines/mm, blaze wavelength = 1.0 μm, blaze angle = 2.88°. See Supplemental Document for further details about the single-pulse terahertz waveform reconstruction and noise analysis.

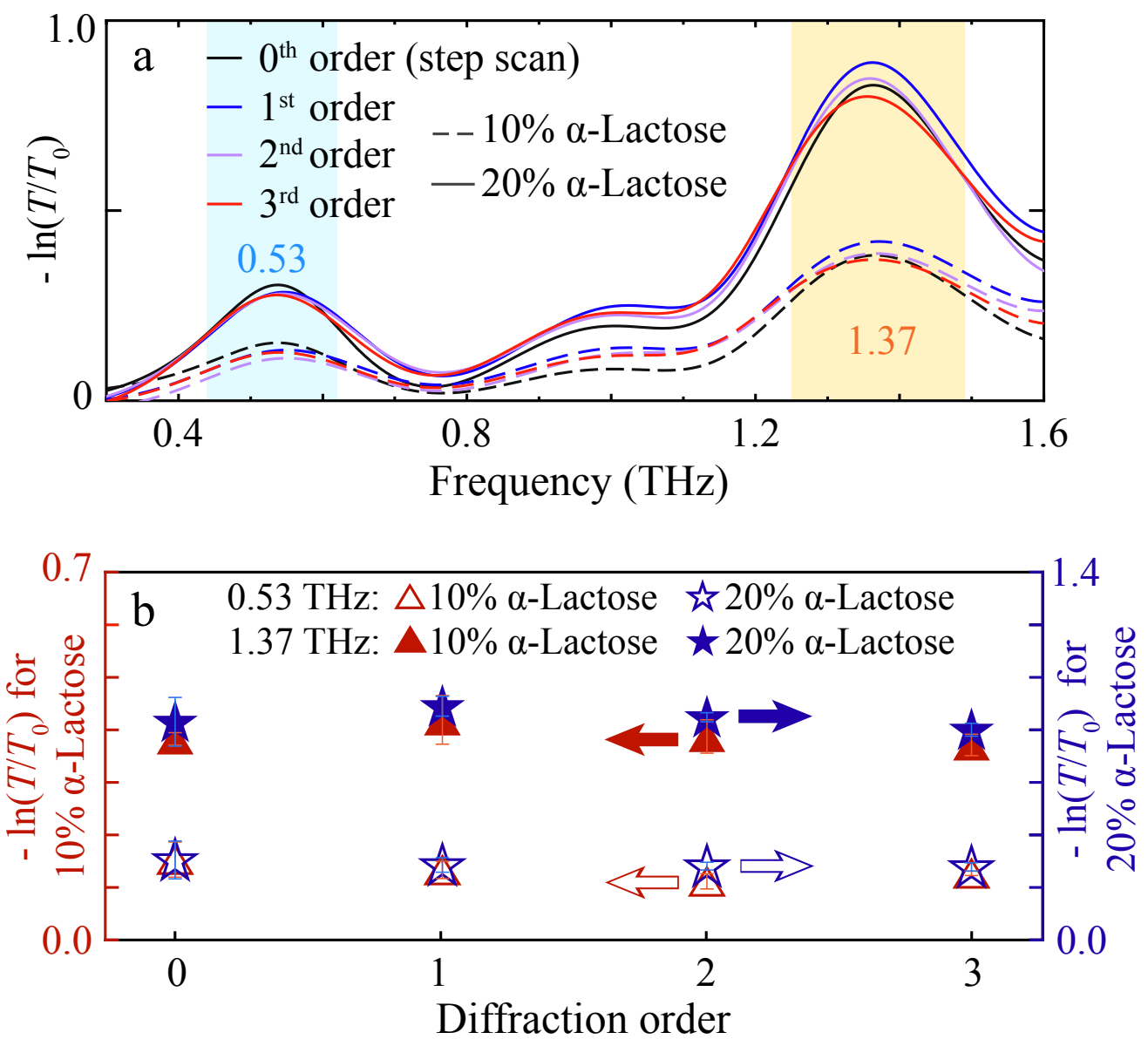

**Fig. 4** Demonstration of spectroscopy measurements on α-lactose monohydrate using higher-order diffractions. We use a 50 lines/mm grating with the Littrow-angle incidence geometry (see Supplemental Document for layout of the optical path and details of the measurement). (a) Relative transmission intensity spectrum of 10% and 20% α-lactose monohydrate ($T$) normalized by the transmission of polyethylene ($T_0$), measured with the $1^{st}$ to $3^{rd}$ order diffractions of the grating in the single-shot scheme, compared with step-by-step EOS scan using the $0^{th}$ order beam. The colored patches mark the α-lactose vibrational modes at 0.53 THz and 1.37 THz. (b) A comparison of the single-shot EOS measurements and the step-by-step EOS measurement of the absorbance of the two vibrational modes of 10% (left axis) and 20% (right axis) α-lactose. The error bar indicates the variation across 3 different spots on the sample plate.

In Fig. 3, we demonstrate that single-shot EOS using higher-order diffractions is compatible with a wide range of diffraction gratings. We compare three reflection gratings with different groove densities, blaze angles and blaze wavelengths. The terahertz waveforms are reconstructed from single-pulse-resolved EOS by triggering the CCD (Andor Luca EMCCD) with the laser repetition (1 kHz) and setting the integration time to 0.5 ms. We then perform statistical analysis on the reconstructed waveforms from various combinations of diffraction orders and gratings. As Fig. 3 shows, the reconstructed waveforms manifest similar data quality (note that ND filters are used for limiting the intensity of certain diffraction orders to prevent CCD saturation). Notably, the signal-to-noise ratio, down to the level of single-pulse-resolved waveforms, is comparable across different diffraction orders and gratings. Therefore, our results indicate the freedom of choice among a large pool of commercially-available gratings with different blaze angles and wavelengths, whose order-dependent diffraction efficiency can be shopped/tailored for realizing the desired single-shot time windows with optimized statistics.

Lastly, we demonstrate real spectroscopy measurements on α-lactose monohydrate using single-shot EOS with higher-order diffractions. 10% and 20% α-lactose monohydrate plates of 1 mm thickness are made by mixing and compressing α-lactose monohydrate (≥ 99.5% purity) with spherical high-density polyethylene powder (average particle size: 20 μm) at 100 °C and 15 MPa for 35min [26]. We then perform terahertz transmission measurements through these samples and the bare polyethylene plate using the $1^{st}$ to $3^{rd}$ order diffractions of a 50 lines/mm grating. Each sample's transmission ($T$) is divided by the transmission of polyethylene ($T_0$) to yield the relative transmission spectrum ($T/T_0$), which is plotted on logarithmic scale in Fig. 4(a). Fig. 4(b) shows the absorbance of the two vibrational modes of α-lactose measured with the three diffraction orders using the single-shot EOS scheme as well as the conventional step-scan EOS scheme. A good consistency is again demonstrated in these spectroscopy results.

In conclusion, we demonstrate that the higher-order diffractions of commercially-available reflection gratings enable a convenient and cost-effective method to realize flexible time windows for single-shot terahertz detection, with almost no compromise of data quality. Importantly, higher-order diffractions allow terahertz EOS to be performed more efficiently than conventional step scan method or $1^{st}$ order diffraction-based single-shot EOS. We foresee wide applications of our proposal in future terahertz spectroscopy investigations, especially in long-time scan pump-probe experiments and multi-dimensional terahertz spectroscopy studies requiring full waveform knowledge.

**Funding.** National Key Research and Development Program of China (2024YFA1408701), National Natural Science Foundation of China (12274286), Yangyang Development Fund.

**Disclosures.** The authors declare no conflicts of interest.

**Data Availability.** Data are available upon request to the corresponding author.